\providecommand{\linenumbers}{}
\documentclass{aa}  
\usepackage{graphicx}
\usepackage{txfonts}
\usepackage{subcaption}
\usepackage{lscape}
\usepackage{placeins}
\usepackage{xcolor,ulem}
\usepackage{amsmath,amssymb}
\usepackage[utf8]{inputenc}
\usepackage[english]{babel}
\usepackage[breaklinks, colorlinks, citecolor=blue]{hyperref}

\begin{document}

\title{New constraints on hadronic Galactic sources using IceCube data}

\author{
V. Vecchiotti\inst{1}\thanks{Corresponding author: vittoria.vecchiotti@inaf.it} 
}

\institute{
INAF Osservatorio Astrofisico di Arcetri, Largo Enrico Fermi 5, 50125 Firenze, Italy
}

\date{Received December 6, 2026; accepted --}

\abstract
{IceCube has recently reported a high-significance detection of Galactic neutrino emission using spatial and spectral template fitting.
%
Among the considered models, CRINGE predicts a neutrino flux compatible with the measured emission level.
%
The CRINGE model accounts for both the diffuse neutrino emission, produced by cosmic-ray interactions during propagation through the interstellar medium, and the contribution from neutrino sources.
However, its diffuse emission was derived before the latest LHAASO measurements of the CR proton spectrum, while its source component relies on an estimate of the unresolved gamma-ray source flux based on the H.E.S.S. detector sensitivity. The latter assumes that all unresolved gamma-ray sources are hadronic, while neglecting a possible hadronic contribution from resolved sources.
%
}
{We aim to constrain the fraction of Galactic gamma-ray source emission produced by hadronic interactions using the latest IceCube data.}
{We revise the CRINGE source component by assuming that only a fraction $\eta$ of the total gamma-ray flux from Galactic sources above TeV energies is produced by hadronic interactions.
We also update the CRINGE diffuse emission component to account for the latest LHAASO measurements of the Galactic cosmic-ray proton spectrum.
}
{We show that the apparent agreement between the original CRINGE prediction and the IceCube measurement is accidental, resulting from the assumptions adopted for both the source and diffuse emission components. 
With our updated model, we find that $\sim13 \%$ of the total gamma-ray emission from Galactic sources has a hadronic origin. Our results are also compatible with independent IceCube measurements that do not rely on template fitting.}
{}


\maketitle
\nolinenumbers

\section{Introduction}
\label{sec:intro}
The detection of Galactic neutrinos has always been challenging, both because of the atmospheric neutrino background and because of their subdominant contribution to the all-sky astrophysical neutrino emission \citep{ANTARES:2016mwq,ANTARES:2017nlh,IceCube:2017trr,ANTARES:2018nyb,ANTARES:2022izu}.
In recent years, ANTARES and IceCube have reported hints of neutrino emission from our Galaxy \citep{ANTARES:2022izu, IceCube:2023ame,ANTARES:2025wvi}, and KM3NeT has also started investigating this component \citep{KM3NeT:2026omo}.
 Most recently, IceCube reported the first $5\sigma$ detection of Galactic neutrinos from the region $|l|\le20^{\circ}$ and $|b|\le15^{\circ}$ \citep{IceCube:2026plr}.
The detection relies on a template-fitting procedure in which the angular and energy distributions of the neutrino flux are fixed according to theoretical models, while the overall normalization is free to vary \citep{IceCube:2026plr}.
In parallel with this analysis, IceCube has investigated the Galactic signal in different regions of the sky using an independent approach that does not rely on the template-fitting procedure.
However, the significance of the signal in this analysis remains below $5\sigma$ \citep{IceCube:2026hqk}.
%

%
Among the considered templates, three characterize the diffuse neutrino emission produced by the interaction of cosmic rays (CRs) with the interstellar medium (ISM), namely the  $\pi_0$ \citep{Ackermann_2012}, KRA$_\gamma^5$ and KRA$_\gamma^{50}$ models \citep{Gaggero:2015xza}, which were used in the previous analysis \citep{IceCube:2023ame}.
In the new analysis, the CRINGE model \citep{Schwefer:2022zly}, which encompasses both the diffuse emission component and a possible source component, is also considered.
Although the data are currently unable to significantly distinguish among the different templates, they constrain the Galactic neutrino flux in the energy range from 1 to $\sim100$ TeV, with all templates yielding compatible results.
%
%
Interesting the best-fit normalization of the CRINGE template is $0.91^{+0.18}_{-0.18}$, indicating that the neutrino signal predicted by CRINGE is compatible with the level observed by IceCube.

However, this apparent agreement should be interpreted carefully, as it depends on the assumptions adopted to construct both the source and diffuse emission components of the CRINGE model.
In particular, the neutrino source component included in CRINGE is derived from an estimate of the unresolved gamma-ray source flux calculated in \cite{Vecchiotti:Tibet}, assuming that the emission is entirely hadronic.
This prescription does not account for a possible hadronic contribution from resolved gamma-ray sources (see, e.g., \citealt{Ambrosone:2023hsz,Menchiari:2026ney,Vecchiotti:2026okk,Moghadam:2026jmy, Seen:2026dbk}).
%
%
Regarding the diffuse emission component, the CRINGE template is derived by numerically solving a CR transport equation with DRAGON \citep{Evoli:2016xgn} and by fitting to CR measurements.
In this procedure, a rescaling in energy and flux of these measurements is allowed to account for possible systematic uncertainties among different detectors  \citep{Schwefer:2022zly}.
The resulting CR proton spectrum is close to the KASCADE measurement \citep{Apel:2013uni} but differs significantly from the more recent spectrum reported by the LHAASO collaboration \citep{LHAASO:2025byy}.

In this Letter, we revisit both components of the CRINGE model.
For the diffuse component, we retain the CRINGE angular distribution while revising its energy dependence to account for the new LHAASO measurement of the CR proton spectrum \citep{LHAASO:2025byy}.
For the source contribution, we consider that a fraction of the total (resolved plus unresolved) gamma-ray flux predicted by \cite{Vecchiotti:Tibet} originates from hadronic interactions and can therefore be converted into a neutrino flux.
We constrain this fraction using the recent fit to the IceCube data obtained with the CRINGE template \citep{IceCube:2026plr}, following a procedure similar to that of \cite{Vecchiotti:2023ill}.
We then compare the updated predictions with the IceCube independent measurements in different regions of the sky \citep{IceCube:2026hqk}.
Finally, we provide a HEALPix map of the neutrino emission associated with gamma-ray sources.

The method is described in Sec.~\ref{sec: Method} a, and the updated source template is presented in Sec.~\ref{sec: sources}. We present our results in Sec.~\ref{sec: Results} and conclude in Sec.~\ref{sec: Conclusion}.

%


\section{Method}
\label{sec: Method}

\subsection{Total Galactic neutrino signal}
The total galactic neutrino emission can be modeled as in \citep{Vecchiotti:2023ill}:
\begin{equation} 
\varphi_{\nu,\,{\rm tot}}\left(E_\nu; \, \eta \right)=\varphi_{\nu,{\rm \,diff}} \left(E_\nu \right) +\varphi_{\nu,\, s} \left(E_\nu; \, \eta \right)
\label{Ftot_nu}
\end{equation}
where $\varphi_{\nu,\,{\rm diff}}$ represents the diffuse neutrino emission produced by CR interactions with the ISM during their propagation in the Galaxy, while $\varphi_{\nu,\,s}$ describes the contribution from Galactic neutrino sources.
The parameter $\eta$ represents the fraction of the total Galactic gamma-ray source emission, including both resolved and unresolved sources, that originates from hadronic interactions and therefore contributes to the neutrino signal.
%
%
In the following, we describe the prescriptions adopted for the two components  and the modifications introduced in this work.

\subsection{Neutrino source component}
\label{Sec:Neutrino source component}

For the the source component, we adopt the one derived in \cite{Cataldo:2020qla} based on a population study of the sources in the H.E.S.S. Galactic Plane Survey (HGPS) \citep{H.E.S.S.:2018zkf}.  
The total gamma-ray flux from resolved and unresolved sources, integrated between $1$ and $100,{\rm TeV}$ in a given sky region $\Delta\Omega$, is given by:
\begin{equation}
\Phi_{\gamma,\, \rm S} = 
\frac{ \mathcal N L_{\rm max}}{4\pi \langle E \rangle (2-\alpha)}\; 
\int_{\rm \Delta \Omega}d^3r \, \rho({\bf r}) \; r^{-2}
\label{phitot}
\end{equation}
where, $L_{\rm max}$ and $\mathcal N$ are the maximum $\gamma$-ray luminosity of the population in the energy range $1-100\,{\rm TeV}$ and the normalization of the high-luminosity end of the luminosity function, respectively.
The parameter $\alpha=1.5$ describes the slope of the luminosity function (see Eq.~\ref{eq: lum} in App.~\ref{App:gamma source}).
We assume a power-law spectrum with spectral index $2.3$, corresponding to the average spectral index of the HGPS sources, yielding an average photon energy $\langle E\rangle=3.25\,{\rm TeV}$ in the considered energy range.
%
The function $\rho({\bf r})$ is the spatial distribution of the Galactic source population, with ${\bf r}$ indicating the source position.
We adopt the pulsar distribution derived by \cite{Lorimer:2006qs} with an exponential dependence on the height above the Galactic plane, $\exp \left(-\left|z  \right|/H\right)$ where $H=0.2\ {\rm kpc}$.
The spatial distribution $\rho({\bf r})$ is normalized to one when integrated over the entire Galaxy.
Further details on the source population model are provided in App.~\ref{App:gamma source}.

Assuming a hadronic origin for the gamma-ray emission, the corresponding per-flavour neutrino flux is obtained through the relation:  $\varphi_{\nu, s}(E_{\nu})=2\varphi_{\gamma, s}(2E_{\nu})$ (as, e.g., \citet{Ahlers:2013xia}).
%
This conversion is adopted to remain consistent with the prescription used in CRINGE \citep{Schwefer:2022zly}.

\subsection{Neutrino diffuse emission component}
\label{sec: diffuse emission}

In this analysis for the diffuse emission component, we adopt the fiducial CRINGE model with an updated energy dependence.
In the recent IceCube analysis, the energy and directional probability density functions (PDFs) entering the likelihood are factorized by assuming a sky-averaged spectrum for all the considered templates \citep{IceCube:2026plr}.
%
We follow the same approach, expressing the CRINGE template as the product of a spatial template and an energy-dependent spectrum\footnote{This factorization is justified by the assumption of spatially uniform CR diffusion in CRINGE, which results in a spatially uniform CR spectrum throughout the Galaxy.}.
%
The diffuse emission can therefore be written as:
\begin{equation}
\varphi_{\nu,  \rm diff}(E_{\nu})=f(E_{\nu}) g(l,b)
\label{eq: CRINGE factorize}
\end{equation}
where $g(l,b)$ describes the spatial distribution of the emission, determined by the spatial distributions of the CR sources and of the ISM, together with the effects of CR propagation (see App.~\ref{app: CRINGE} for details).
%
The energy-dependent component can be expressed as
\begin{equation}
f(E_{\nu})\propto \int_{E_{\nu}}^{\infty} dE\; \frac{d \sigma_{pp \rightarrow  \nu}(E,E_{\nu})}{dE_{\nu}} \varphi_{CR,\odot}(E)
\end{equation}
where $d \sigma_{pp \rightarrow  \nu}(E,E_{\nu})/dE_{\nu}$ is the AAFRAG differential production cross-section \citep{AAFRAGpython,AAFRAG2022} and $\varphi_{CR, \odot}(E)$ represents the local CR flux, expressed in terms of the nucleon energy $E$.
We verify that the spectral shape is well reproduced by considering the local proton spectrum fitted by CRINGE, without explicitly accounting for heavier nuclei, whose contribution to the diffuse emission is subdominant.
However, the CRINGE proton spectrum does not reproduce the latest measurements by the LHAASO experiment \citep{LHAASO:2025byy} (see Fig.~\ref{fig: CR spectrum} in App.~\ref{app: CRINGE}).
We therefore update $f(E_{\nu})$ by replacing the CRINGE local proton spectrum with the best-fit spectrum obtained including the LHAASO data \citep{Castro:2025wgf}.
The updated proton spectrum, compared with the original CRINGE parametrization and the available CR measurements, is shown in Fig.~\ref{fig: CR spectrum}.

\vspace{-0.2cm}
\section{Updated source template and hadronic fraction}
\label{sec: sources}

The neutrino source component in CRINGE follows the derivation of \cite{Cataldo:2020qla}, summarized in Sec.~\ref{Sec:Neutrino source component} and in App.~\ref{App:gamma source}.
The unresolved-source flux is obtained from Eq.~\ref{eq: phiunr}, assuming a detection threshold of $\Phi_{\rm th}=0.1 \Phi_{\rm CRAB}$ corresponding to the H.E.S.S. completeness threshold, where $\Phi_{\rm CRAB}=2.26 \times10^{-11} \, \rm cm^{-2} \, s^{-1}$.

The CRINGE model converts the entire unresolved gamma-ray source
component into neutrinos, effectively assuming that all unresolved gamma-ray sources have a hadronic origin.
At the same time, the model does not account for a possible hadronic contribution from resolved gamma-ray sources, implicitly assuming that they are entirely leptonic.

In this work, we relax these assumptions by introducing the parameter $\eta$, which represents the fraction of the total Galactic gamma-ray emission (resolved and unresolved) that has hadronic origin, following the approach of \citep{Vecchiotti:2023ill}.
Instead of converting only the unresolved component into neutrinos, we consider the
total source flux  $\varphi_{\gamma, \rm s}$ and assume that a fraction $\eta \le 1$ originates from hadronic interactions.
We then use the latest IceCube data \citep{IceCube:2026plr} to constrain this fraction.

\vspace{-0.3cm}
\subsection{Correction of the unresolved source template }
%
In addition to revisiting the physical assumptions of the source component, we identify some inconsistencies in the publicly available CRINGE implementation.
To assess their impact, we independently reconstruct the unresolved-source template, hereafter referred to as V22, using the same best-fit parameters adopted in CRINGE \citep{Vecchiotti:Tibet}.

The main discrepancy concerns the spatial distribution of the sources, which differs from the one of \cite{Lorimer:2006qs} adopted in the original model \cite{Cataldo:2020qla}. 
We therefore provide an updated HEALPix template for both the unresolved and total Galactic neutrino source emission, based on V22.

The discrepancy between the two implementations is quantified in Table~\ref{tab:unresolved_ratio}, which reports the ratio of the CRINGE to V22 unresolved-source intensities in different sky regions.
In particular, CRINGE predicts $\sim35\%$ less signal in the sky region probed by the new IceCube analysis.
A more detailed comparison of the two templates is provided in
App.~\ref{app: CRINGE unresolved}.


\begin{table}
\caption{Ratio of the CRINGE unresolved-source neutrino intensity to the unresolved-source intensity calculated following V22 \citep{Vecchiotti:Tibet}, for a flux threshold $\Phi_{\rm th} = 0.1\,\Phi_{\rm Crab}$.}
\label{tab:unresolved_ratio}
\centering
\begin{tabular}{l| c }
\hline\hline
Sky region & $\varphi_{\rm CRINGE, unr}/\varphi_{\rm V22}$ \\
\hline
$|l| < 20^\circ$, $|b| < 15^\circ$         & 0.64 \\ 
\hline
$|l| < 80^\circ$, $|b| < 8^\circ$          & 0.67 \\ 
$|l| > 80^\circ$, $|b| < 8^\circ$          & 1.76 \\ 
$|b| > 8^\circ$                            & 1.26 \\ 
\hline
\end{tabular}
\tablefoot{The fluxes are averaged over each sky region.}
\end{table}



\vspace{-0.3cm}
\section{Results}
\label{sec: Results}

\begin{figure}[ht]
\includegraphics[width=0.45\textwidth]{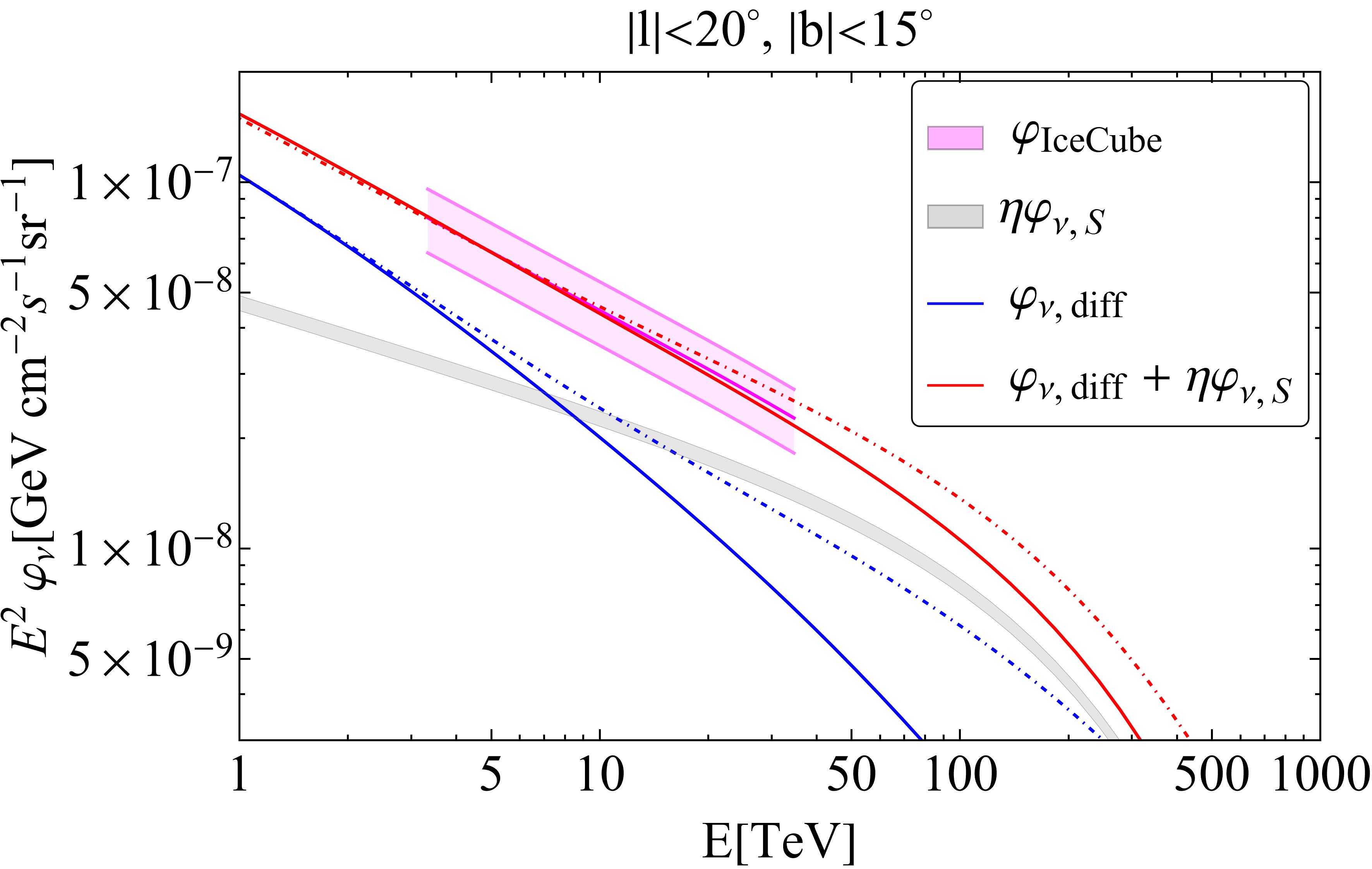}
\caption{Differential energy spectra of the single-flavour neutrino emission. The magenta region shows the IceCube best-fit for the CRINGE model. The blue solid (dot-dashed) line represents the standard (modified) CRINGE diffuse emission. The gray band rapresents the neutrino source contribution required to fit the IceCube data, with the range corresponding to $\eta=13 \%-15 \%$ derived with the two considered diffuse emission models. The red solid (dot-dashed) line shows the sum of the standard (modified) diffuse and source components.}
\label{fig: IceCubeNew}
\end{figure}

\begin{figure*}[ht]
\centering
\includegraphics[width=0.45\textwidth]{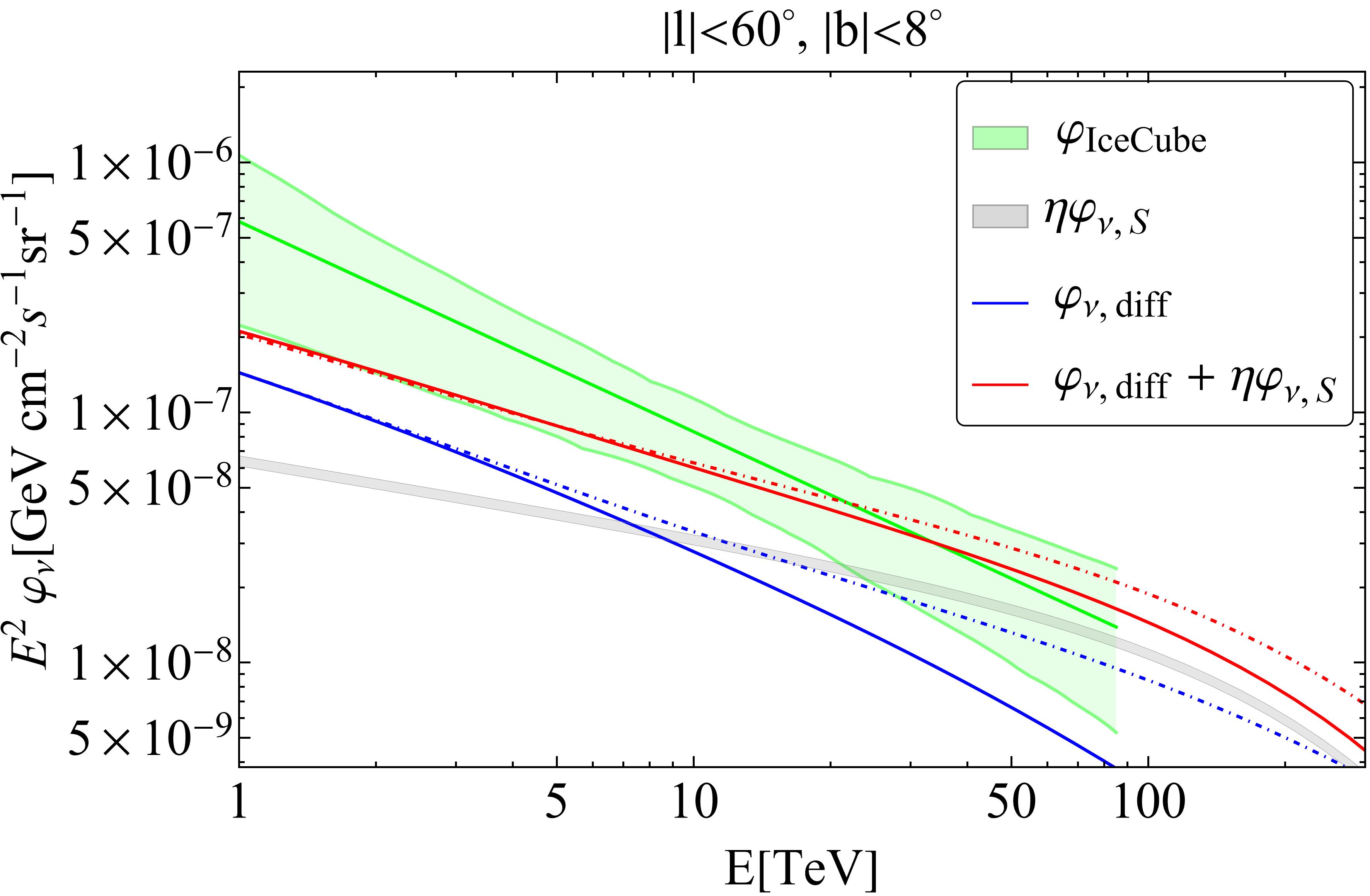}
\includegraphics[width=0.43\textwidth]{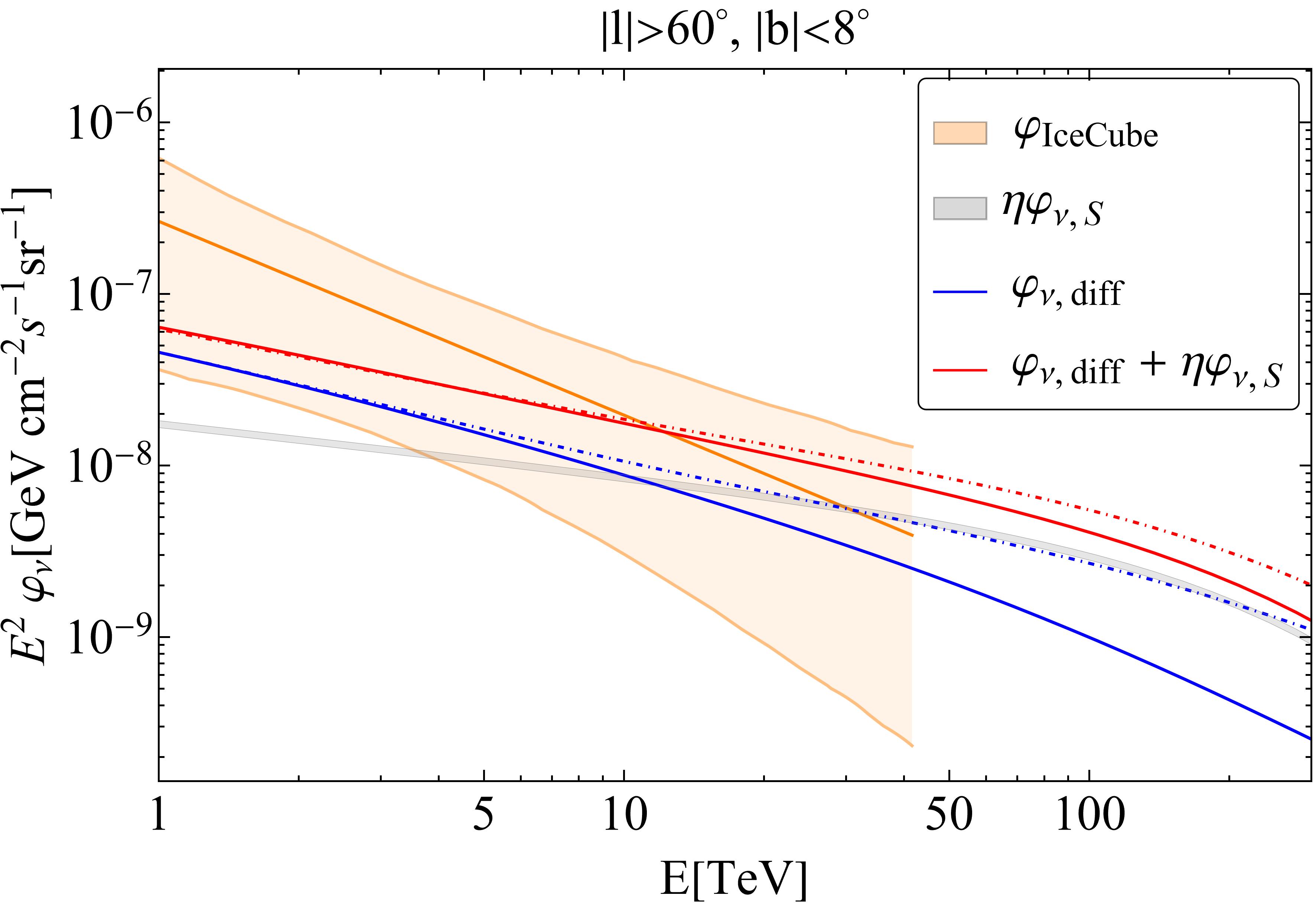}
\caption{Differential energy spectra of the single-flavour neutrino emission in two different sky regions. The green and orange bands show the IceCube measurements \citep{IceCube:2026hqk}. 
The other lines are the same as in Fig.~\ref{fig: IceCubeNew}.
}
\label{fig: IceCube New 2}
\end{figure*}

%
%
In Fig.~\ref{fig: IceCubeNew}, we compare the modified and standard CRINGE diffuse emission (dor-dashed and solid blue lines, respectively) with the IceCube data obtained using the same spatial template (magenta band) \citep{IceCube:2026plr}.
The different assumptions on the CR proton spectrum translate into a $\sim40 \%$ difference in the predicted diffuse neutrino flux at $35 \, \rm TeV$, corresponding to the highest-energy end of the IceCube best-fit, with the discrepancy increasing towards higher energies.

The red dot-dashed (solid) line shows the sum of the modified (standard) CRINGE diffuse emission and neutrino source component, obtained for $\eta=0.13$ ($\eta=0.15$) fitted to the IceCube data.
The corresponding source contribution is shown by the gray band.
Independently of the adopted diffuse emission model, we find that only a relatively small fraction, $\eta=13\%-15\%$, of the total Galactic gamma-ray source emission needs to have a hadronic origin to reproduce the IceCube best-fit.
This result differs by $\sim20\%-30\%$ from the constraint derived in \cite{Vecchiotti:2023ill}, mainly due to the different assumptions adopted in the two analyses (see App.~\ref{app: comparison}).

The source contribution becomes increasingly important above $\sim 10$ TeV due to its harder spectrum, and dominates the neutrino emission at the highest energies. 
This indicates that the high-energy end of the IceCube measurement is primarily associated with Galactic sources.

We further test the resulting model predictions against the independent IceCube measurement obtained without template fitting \citep{IceCube:2026hqk}. 
For this comparison, we use the total neutrino flux, fixing $\eta$ to the best-fit values obtained above.
%
The comparison is shown in Fig.~\ref{fig: IceCube New 2} in two different sky regions. 
The overall normalization of our predictions is consistent with the IceCube measurements in both regions, this agreement indicates that the combined diffuse and source components provide a compatible description of the neutrino intensities measured in these two regions.
%
Moreover, the same best-fit values of $\eta$ seem to provide a compatible normalization in both regions, suggesting that a similar hadronic fraction can describe the source emission in different parts of the Galactic plane. 

However, our model systematically predicts a harder spectrum than that measured by IceCube in both regions.
%
In the outer region, $|l|>60^{\circ}$ and $|b|<8^{\circ}$ (right panel of Fig.~\ref{fig: IceCube New 2}), the tension could be reduced by considering a subdominant source component, since the diffuse component alone (blue lines) is already compatible with the IceCube data.
However, when considering the inner region, $|l|<60^{\circ}$ and $|b|<8^{\circ}$ (see left panel of Fig.~\ref{fig: IceCube New 2}), a source contribution is required to reproduce the observed normalization.
Finally, modifying the source spectral assumptions does not provide a straightforward solution to this discrepancy.
Since the average source spectral index in the energy range probed by IceCube is constrained by gamma-ray observations to be  $\sim2.3$ \citep{H.E.S.S.:2018zkf}, we focus on variations of the cutoff energy.
In particular, lowering the cutoff energy 
reduces the source contribution at high energies, preventing us from reproducing the highest-energy part of the IceCube signal (see App.~\ref{app: cutoff}). 

We note that the statistical significance of these template-independent measurements is limited, reaching $3.83\sigma$ in the inner region and $1.28\sigma$ in the outer region \citep{IceCube:2026hqk}.
  

\vspace{-0.2cm}
\section{Conclusion}
\label{sec: Conclusion}

In this paper, we use the recent IceCube measurements of the Galactic plane neutrino emission \citep{IceCube:2026plr} to constrain the fraction of the Galactic gamma-ray source emission originating from hadronic interactions.
%
To this end, we revise the CRINGE template \citep{Schwefer:2022zly}, which accounts for both diffuse neutrino emission from CR interactions with the ISM and a source component associated with Galactic gamma-ray sources.

%
First, we identify an inconsistency in the spatial distribution implemented in the publicly available CRINGE source template, which differs from the pulsar distribution \citep{Lorimer:2006qs} adopted in the original model \citep{Vecchiotti:Tibet}.
%
%
This inconsistency leads to a difference of about $35 \%$ in the predicted source emission within the IceCube analysis region.
We also relax the original assumption that all unresolved gamma-ray sources have a hadronic origin, introducing a parameter $\eta$ that describes the hadronic fraction of the total (resolved and unresolved) gamma-ray source emission. 
%
Second, we update the energy dependence of the CRINGE diffuse component using the latest CR proton measurements from LHAASO \citep{LHAASO:2025byy}, while keeping its original spatial distribution.

By comparing the resulting diffuse and source components with the Icecube best-fit result, we obtain $\eta\sim 0.13-0.15$, indicating that only a relatively small fraction of the total Galactic gamma-ray source emission needs to be of hadronic origin to account for the neutrino signal.

Finally, we compare our model predictions with independent IceCube measurements obtained without the template fitting procedure \citep{IceCube:2026hqk} in two different sky regions. 
By fixing $\eta$ to our best-fit values, we find that, while the overall normalization of our predictions is consistent with the independent IceCube measurements, our model systematically predicts a harder spectrum than that measured by IceCube.
This tension cannot be fixed by modifying the source spectral assumptions without compromising the reproduction of the highest-energy neutrino signal, and requires further investigation.

Finally, we remark that the normalization of the original CRINGE template obtained by IceCube, $0.91^{+0.18}_{-0.18}$, being compatible with unity, does not necessarily validate its underlying physical assumptions.
In particular, CRINGE converts only the emission from unresolved gamma-ray sources into neutrinos, and implements a spatial distribution that is inconsistent with the one adopted in the original source model.
Our results therefore highlight the importance of
revisiting both the spatial and spectral assumptions underlying Galactic neutrino templates.

\begin{acknowledgements}
\label{sec:acknowledgement}
The author is grateful to E. Amato, G. Peron for interesting discussions. 
The work of V. V. is supported by the European Union’s Horizon Europe research and innovation program under the Marie Skłodowska-Curie grant agreement No. 101208655 (CORNO GRANDE–COnstRaiNing the Origin of Galactic cosmic RAys using gamma-ray and Neutrino Diffuse Emissions).
\end{acknowledgements}

\bibliographystyle{aa}
\bibliography{bibliography}

\begin{appendix}
\nolinenumbers

\section{Gamma-ray source population}
\label{App:gamma source}

The cumulative $\gamma$-ray source signal is calculated following the approach of \cite{Cataldo:2020qla}.
The source spatial and luminosity distribution can be factorize as:
\begin{equation}
\frac{dN}{d^3 r\,dL} = \rho\left({\bf r} \right) Y \left(L\right)  
\label{SpaceLumDist}
\end{equation}
where ${\bf r}$ indicates the source position and $L$ is the source $\gamma$-ray intrinsic luminosity in the $1-100\, {\rm TeV}$ energy range. 

The source luminosity function $Y(L)$ is described by:
\begin{equation}
Y(L)=\frac{\mathcal N}{L_{\rm max}}\left(\frac{L}{L_{\rm max}}\right)^{-\alpha}
\label{eq: lum} 
\end{equation}
in the luminosity range $L_{\rm min}\le L \le
L_{\rm max}$.
In the above relation, $L_{\rm max}$ and $\mathcal N$ are the maximum TeV $\gamma$-ray luminosity of the population and the high-luminosity normalization of the luminosity function, respectively.

The unresolved sources, in a given sky region $\Delta \Omega$, integrated in $1-100\,{\rm TeV}$ can be estimated as \citep{Cataldo:2020qla}:
\begin{equation}
\Phi_{\gamma,\, \rm S}^{unr} = 
\Phi_{\rm th} \int_{L_{\rm min}}^{L_{\rm max}}dL\, Y(L)\, \bar{D}(L)^2\; 
\int_{\rm \Delta\Omega}d\Omega\int_{\bar{D}(L)}^{30 \, \rm kpc}dr \, \rho({\bf r})
\label{eq: phiunr derivation}
\end{equation}
where $\rho({\bf r})$ is expressed in Galactic coordinates and
\begin{equation}
\bar{D} = \sqrt{\frac{L}{(4\pi \Phi_{\rm th} \langle E \rangle)}}
\end{equation}
is the maximum distance at which a source with luminosity $L$ can be detected, and $\Phi_{\rm th}$ the flux threshold of the considered experiment.

Starting from Eq.~\ref{eq: phiunr derivation}, we can exchange the order of integration, integrating over luminosity at a fixed source distance, rather than imposing a lower integration limit on the source distance.
The expression can then be rewritten as:
\begin{equation}
\Phi_{\gamma,\, \rm S}^{unr} = \Phi_{\rm th} \int_{\rm \Delta\Omega}d\Omega\int_{0 }^{30 \, \rm kpc}dr \, \rho({\bf r})
\int_{L_{\rm min}}^{\min[L_{\rm th}(r),\, L_{\rm max]}}dL\, Y(L)\, \bar{D}(L)^2 
\end{equation}
where $L_{\rm th}(r)=4 \pi r^2 \langle E \rangle \Phi_{\rm th}$ is the maximum luminosity of a source at distance r that remains unresolved.

Neglecting the upper luminosity bound $L_{\max}$, which does not appreciably affect the resulting flux, we obtain:
\begin{equation}
\Phi_{\gamma,\,\rm s}^{\rm unr} \simeq \frac{\mathcal{N} \Phi_{\rm th}^{2-\alpha}}{(2-\alpha)}
  \left(\frac{L_{\max}}{4\pi \,\langle E \rangle}\right)^{\alpha-1}
 \int_{\Delta \Omega}d\Omega \int_{0}^{30 \, \rm kpc}d r \,\rho({\bf r}) \, r^{2(2-\alpha)}
\label{eq: phiunr}
\end{equation}

\section{CRINGE fiducial model}
\label{app: CRINGE}
Here, we summarise the main assumptions underlying the CRINGE diffuse emission model.
In the fiducial CRINGE model, the CR  source distribution follows \cite{Ferriere:2001rg}, while the ISM distribution is taken from the GALPROP gas map described as $^{\rm T}150^{\rm C}5$ in \cite{Ackermann:2012ApJ}.
%
The uncertainties related to the choice of gas maps and CR source distribution are independent of energy and remain below  $\sim 10 \%$ \citep{Schwefer:2022zly}. 

\begin{figure}[ht]
\includegraphics[width=0.45\textwidth]{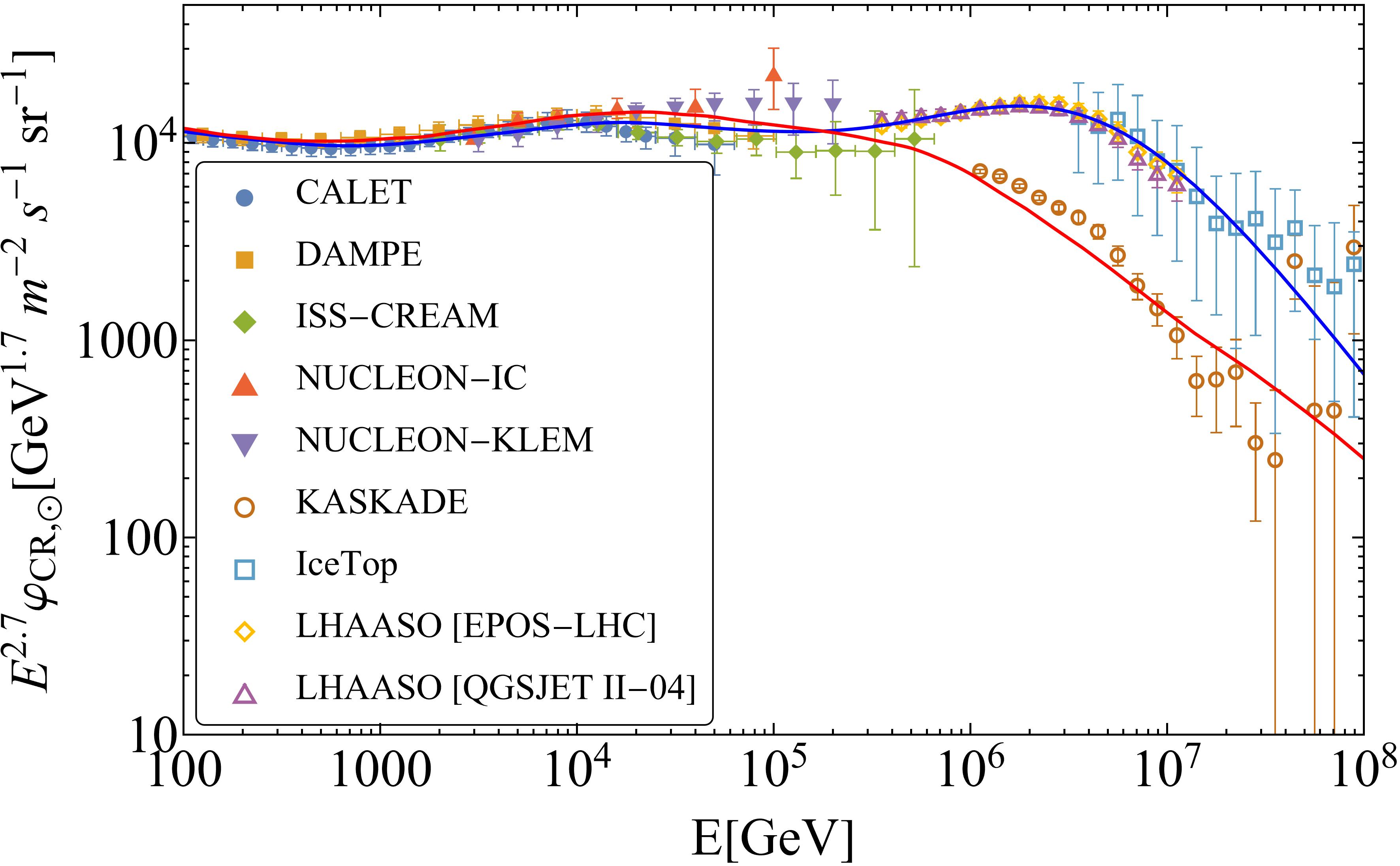}
\caption{Best fit CR proton spectrum from CRINGE \citep{Schwefer:2022zly} in red and from \cite{Castro:2025wgf} in blue compared with proton data from LHAASO \citep{LHAASOprotons}, IceTop \citep{IceCube:2019hmk}, KASKADE \citep{Apel:2013uni} CALET \citep{CALET:2022vro}, DAMPE \citep{DAMPE:2019gys}, ISS-CREAM \citep{2022ApJISS-CREAM}, NUCLEON-IC, and NUCLEON-KLEM \citep{2019AdSpR_NUCLEON}.
}
\label{fig: CR spectrum}
\end{figure}

The diffuse emission component is obtained by numerically solving the CR transport equation with DRAGON \citep{Evoli:2016xgn} and fitting the resulting predictions to CR measurements.
The CR proton spectrum resulting from the propagation calculation is shown in Fig.~\ref{fig: CR spectrum}, as a red solid line, together with the best-fit spectrum to the CR data (blue solid line) \citep{Castro:2025wgf}, obtained from a combined fit to the available measurements, which also includes the recent LHAASO proton measurements \citep{LHAASO:2025byy}.

\section{Inconsistency of the CRINGE unresolved source template}
\label{app: CRINGE unresolved}

\begin{figure}[ht]
\centering
\includegraphics[width=0.45\textwidth]{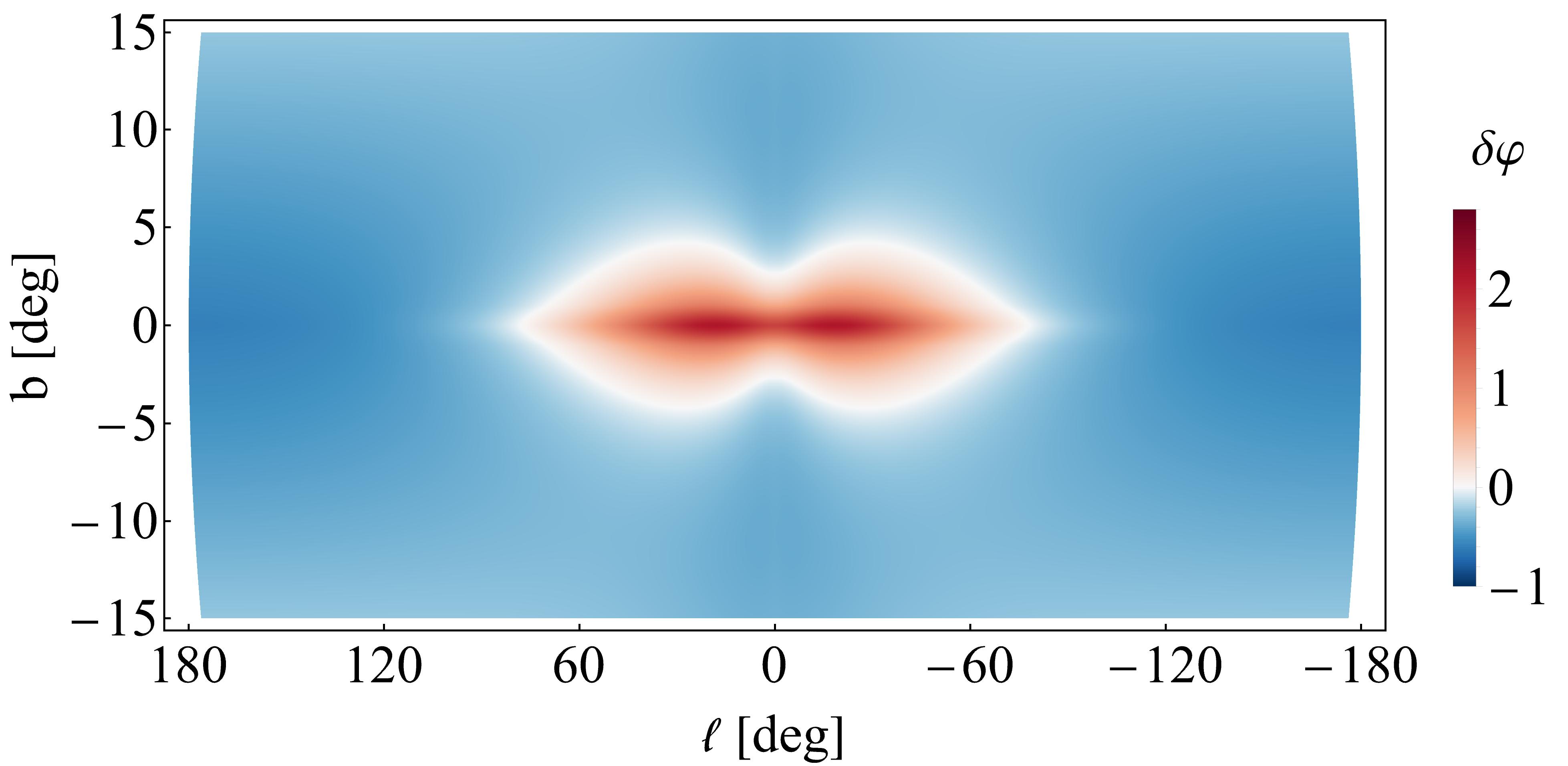}
\caption{Relative difference between the V22 and CRINGE source templates, normalized to the CRINGE prediction.}
\label{fig: Cringe residuo}
\end{figure}

In order to calculate the neutrino source contribution, CRINGE relies on the model of \cite{Cataldo:2020qla}, adopting the best-fit parameters used in the calculation of \cite{Vecchiotti:Tibet}, namely $L_{\rm max}=4.9^{+3.0}_{-2.1} \times 10^{35}{\rm erg\;s^{-1}}$ and  $\mathcal{N} = 17^{+14}_{-6}$ for $\alpha=1.5$. 
The source spectrum of all sources is assumed to follow a power-law with spectral index $\beta=2.3$ and an exponential cutoff at $E_{\rm cut}=500$ TeV.
Introducing this cutoff doesn't significantly affect the average photon energy, provided that $E_{\rm cut} > 100$ TeV.
In particular, for $E_{\rm cut}=500$ TeV, the variation in $\langle E \rangle$ is below 2 \%\footnote{The best-fit value of $\mathcal{N}$ is insensitive to changes in the spectral assumption, while $L_{\rm max}$ scales proportionally with the corresponding variation in $\langle E \rangle$. As a consequence, if the spectral assumption is changed, $L_{\rm max}/\langle E \rangle$ remains constant and $\Phi_{\gamma, \, \rm S}$ and $\Phi_{\gamma, \, \rm S}^{\rm unr}$ remain unchanged.}.

As mentioned in the main text, the CRINGE source model \citep{Schwefer:2022zly} should be exactly the same as V22 \citep{Vecchiotti:Tibet}.
However, we found two main inconsistencies in the implementation of the above mentioned source model.

The first concerns the definition of the average photon energy. In V22, $\langle E\rangle = 3.25$~TeV is calculated over the energy range 1-100~TeV for a power-law with $\beta = 2.3$.
In CRINGE, instead, the average energy is defined as $\langle E\rangle = (\beta-1)/(\beta-2)$~TeV $= 4.33$~TeV, corresponding to the same power-law spectrum integrated from 1 TeV to infinity.
Since the best-fit parameters were derived using the $1-100$ TeV energy interval, adopting the latter definition introduces an inconsistency in the calculation of the unresolved-source flux.
This leads to an overall difference between the two models of about 15 \%, with CRINGE systematically predicting a lower flux than V22
We estimate this difference by calculating the unresolved source component according to V22, using the two different definitions of the average photon energy.

The second inconsistency concerns the spatial distribution implemented in CRINGE, which appears to differ from the pulsar distribution derived by \cite{Lorimer:2006qs}, for which the best-fit parameters in \cite{Cataldo:2020qla} were obtained.
In Figure \ref{fig: Cringe residuo}, we show the relative difference between the two templates, defined as:
\begin{equation}
\delta \Phi =\frac{\Phi_{\rm V22}-\Phi_{ CRINGE}}{\Phi_{\rm CRINGE}}
\label{eq: residuo}
\end{equation}
This leads locally to up to a factor of 2 difference, depending on the considered sky region.
The difference can reach a factor of approximately two in some sky regions. Within the angular region considered by IceCube \citep{IceCube:2026plr}, the total difference is $\sim35 \%$, with V22 predicting a higher flux.

\section{Comparison with previous constraints}
\label{app: comparison}
Here, we compare our best-fit values of $\eta$ with the constraint derived in \cite{Vecchiotti:2023ill}.

\begin{figure}[ht]
\includegraphics[width=0.45\textwidth]{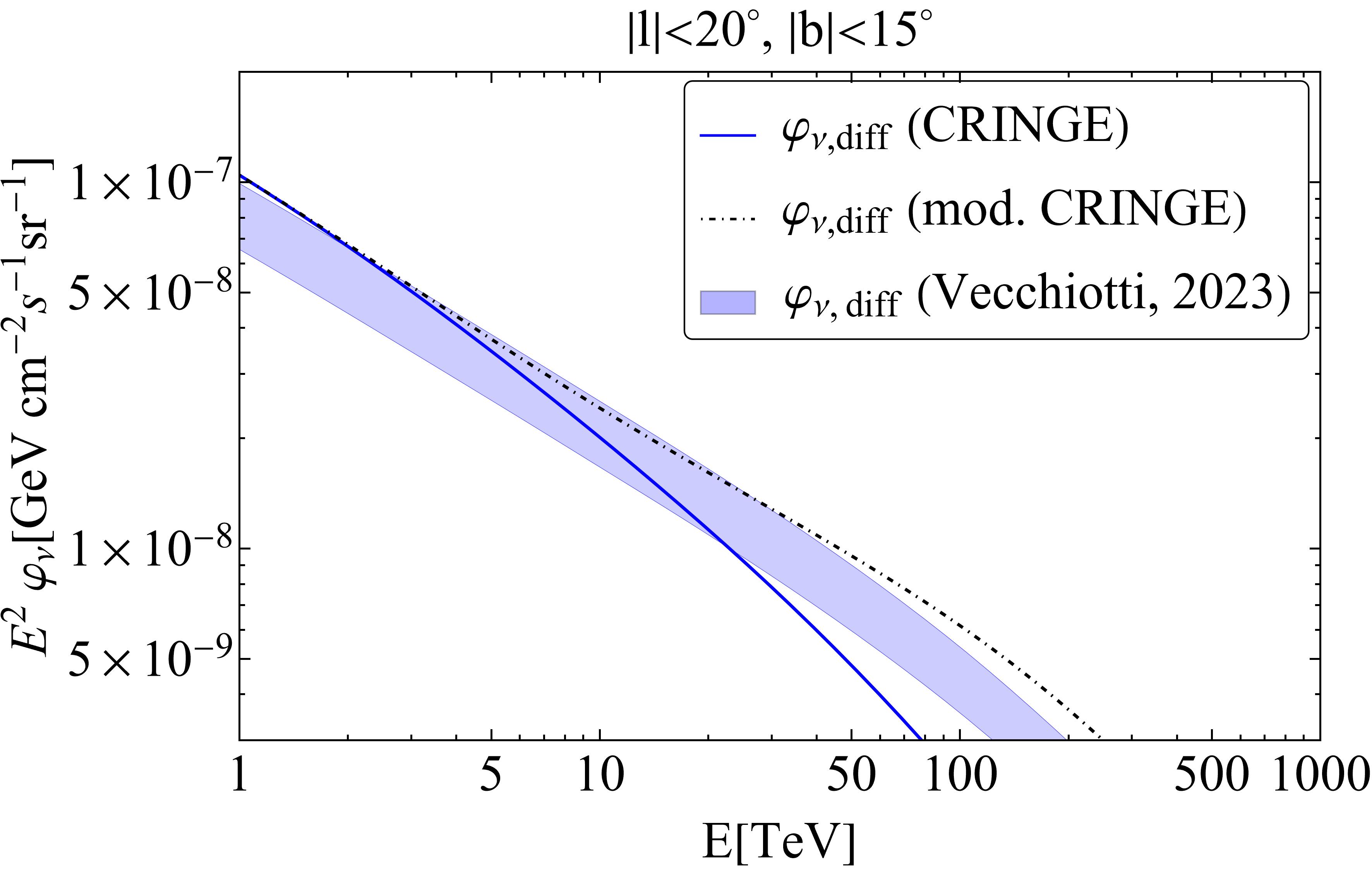}
\caption{Comparison of different diffuse neutrino emission models in the angular region considered in the IceCube analysis \citep{IceCube:2026plr}. The blue band represents the diffuse emission calculated following \citep{Vecchiotti:2023ill} while the blue solid and black dot-dashed lines show the standard and modified CRINGE diffuse emission models, respectively.}
\label{fig: IceCubeNew1}
\end{figure}

In \cite{Vecchiotti:2023ill}, the diffuse emission is calculated following \cite{Pagliaroli:2016,Cataldo:2019qnz} which is compatible within uncertainties with the CRINGE diffuse emission model in the energy range probed by IceCube (see Fig.~\ref{fig: IceCubeNew1}).
In particular, the spectral dependence is compatible with that of the modified CRINGE model, which incorporates the latest LHAASO measurements of the proton spectrum.
The source component is also very similar to the one considered in this work, with the main difference lying in the assumed source spectrum.
In particular, \cite{Vecchiotti:2023ill} first adopts a CR proton spectrum and then calculates the corresponding neutrino spectrum using the hadronic cross-sections from \cite{Kelner:2006tc}.

%
To ensure a meaningful comparison, we consider only the best-fit value obtained in \cite{Vecchiotti:2023ill} for a proton cutoff energy of $5$ PeV, which can be compared with our results obtained by assuming an exponential cutoff in the gamma-ray spectrum at $500$ TeV.
Under this assumption,\cite{Vecchiotti:2023ill} obtained $\eta=0.18$ which differs from our result by approximately $20\%-30\%$, mainly due to the different spectral assumptions.

To verify this interpretation, we repeat our estimate of $\eta$, retaining the diffuse emission model adopted in this work (the modified CRINGE) while using the same assumptions for the source spectrum as in \cite{Vecchiotti:2023ill}. We obtain $\eta\sim0.18$, in agreement with their result.

\section{Effect of different spectral assumptions}
\label{app: cutoff}
In this section, we investigate the impact of changing the spectral assumptions of the source model.
As discussed in the main text, we focus on variations of the cutoff energy, keeping the average spectral index of the population of sources fixed to $2.3$, as constrained by H.E.S.S. observations in the $2-60$ TeV gamma-ray energy range \citep{H.E.S.S.:2018zkf}, which corresponds to the neutrino energy range probed by IceCube.

\begin{figure}[ht]
\includegraphics[width=0.45\textwidth]{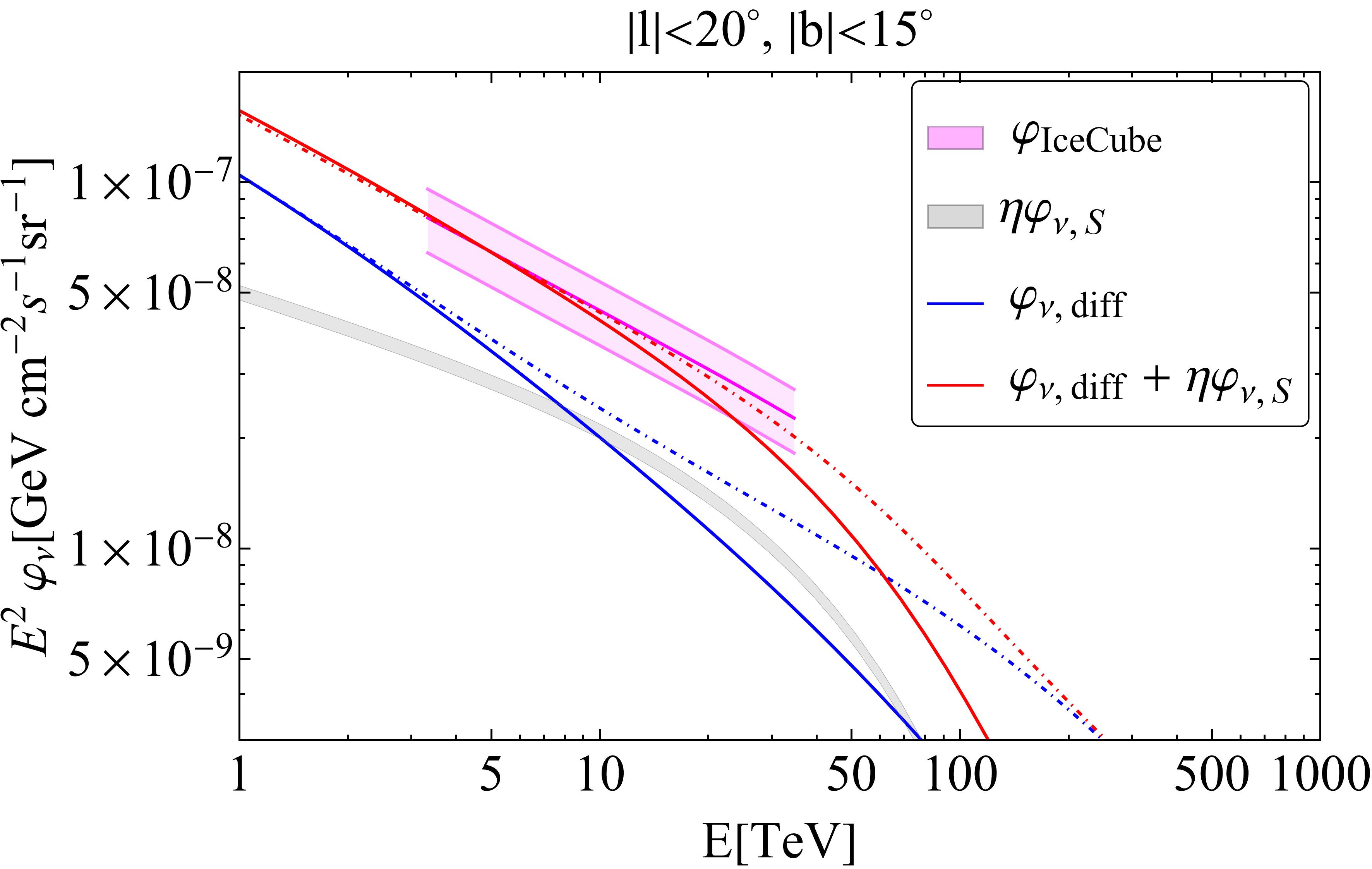}
\caption{Same as Fig.~\ref{fig: IceCubeNew}, but assuming a cutoff energy of $E_{\rm cut}=100$ TeV in the average source spectrum and $\eta=0.14-0.16$.}
\label{fig: IceCubeNewEcut100TeV}
\end{figure}

For each choice of cutoff energy, we recalculate the hadronic fraction $\eta$.
%
Lowering the cutoff energy softens the overall spectrum but also suppresses the source contribution at high energies. In particular, we find that $E_{\rm cut}=100$ TeV is the lowest cutoff value for which the model can still reproduce the IceCube data, see Fig.~\ref{fig: IceCubeNewEcut100TeV}.

\end{appendix}

\end{document}